\documentclass{article}

\usepackage[preprint]{neurips_2026}  

\usepackage[utf8]{inputenc}
\usepackage[T1]{fontenc}
\usepackage{hyperref}
\usepackage{url}
\usepackage{booktabs}
\usepackage{amsfonts}
\usepackage{amsmath}
\usepackage{nicefrac}
\usepackage{microtype}
\usepackage{xcolor}
\usepackage{graphicx}
\usepackage[inline,shortlabels]{enumitem}

\hypersetup{
  colorlinks = true,
  linkcolor  = black,
  citecolor  = black,
  urlcolor   = blue!60!black,
  pdftitle   = {Beyond Better Algorithms: A European Perspective on AI Deployment for Distributed Energy Systems},
  pdfauthor  = {},          
}

\newif\ifdrafting
\draftingtrue          

\ifdrafting
  \newcommand{\todo}[1]{\textcolor{red}{\small[TODO: #1]}}
  \newcommand{\note}[1]{\textcolor{blue!70!black}{\small[#1]}}
\else
  \newcommand{\todo}[1]{}
  \newcommand{\note}[1]{}
\fi

\newcommand{\eg}{e.g.,\ }

\usepackage[nameinlink]{cleveref}
\crefname{figure}{Fig.}{Figs.}
\Crefname{figure}{Figure}{Figures}
\crefname{equation}{Eq.}{Eqs.}
\Crefname{equation}{Equation}{Equations}
\crefname{section}{§\!}{§§\!}
\crefname{table}{Table}{Tables}
\crefname{appendix}{Appendix}{Appendices}

\title{Beyond Better Algorithms: A European Perspective on AI Deployment for Distributed Energy Systems}

\author{ 
Fabio Pavirani \\ IDLab, Ghent University \\ imec \And 
Jonas Van Gompel \\ Energised Futures \\ powered by Centrica \And
Gargya Gokhale \\ Energised Futures \\ powered by Centrica \AND 
Seyed Soroush Madahi Karimi \\ IDLab, Ghent University \\ imec \And
Aleksei Mashlakov \\ Energised Futures \\ powered by Centrica \AND 
Bert Claessens \\ Beebop.ai \\ IDLab, Ghent University \\ imec \And 
Chris Develder \\ IDLab, Ghent University \\ imec}

\author{ 
Fabio Pavirani$^{1}$ \And 
Jonas Van Gompel$^{2}$ \And 
Gargya Gokhale$^{2}$ \AND 
Seyed Soroush Karimi Madahi$^{1}$ \And 
Aleksei Mashlakov$^{2}$ \AND 
Bert Claessens$^{1,3}$ \And 
Chris Develder$^{1}$ \AND
\\ $^{1}$ IDLab, Ghent University - imec \\ $^{2}$ Energised Futures, powered by Centrica \\ $^{3}$ Beebop.ai }

\begin{document}

\maketitle

\begin{abstract}
Despite extensive research and strong experimental results, AI has not reached widespread deployment in power-system operations. 
Its appropriate role cannot be determined uniformly across the grid: the autonomy assigned to AI should reflect the consequences of its possible failures, with stronger safeguards and human oversight in safety-critical applications. 
However, even where substantial autonomy could already be justified, deployment remains limited. 
We argue that this is no longer primarily an algorithmic problem, but the result of three mutually reinforcing barriers:
\begin{enumerate*}[(i)]
\item practitioners lack credible real-world evidence on which to base trust; 
\item AI expertise and power-system practice remain insufficiently integrated; and
\item current market and regulatory designs often fail to make AI-enabled services economically viable. 
\end{enumerate*}
We argue that long-term, operator-embedded projects on real assets should become a central research priority rather than a final implementation step. 
Such projects can demonstrate whether AI systems remain reliable and valuable under actual operating conditions, build the interdisciplinary capabilities needed for their integration and maintenance, and establish a viable path from experimental pilots to sustained operation. 
Progress in power-system AI should therefore be measured not only by improvements on simulated benchmarks, but by whether AI systems can be trusted, integrated, and sustained in practice.
\end{abstract}

\section{Introduction}
\label{sec:intro}
Advancing the necessary decarbonization of energy supply through green and renewable sources is significantly complicating the management of modern power grids. 
Moreover, the fast integration of prosumers (end-user consumers equipped with production assets), energy storage assets, and electrification of, for instance, transportation (electric vehicles) and heating/cooling (heat pumps) further burden the traditional unidirectional management of the power grid. 
To tackle these challenges, extensive research has been conducted to enhance the operation and management of modern power grids, exploiting the advances in data-driven tools (typically referred to with the umbrella term of AI). 
Extensive research has explored AI applications across the power system, from transmission-system operation (e.g., state estimation, contingency analysis, and operator decision support) to distributed energy resources and end-user flexibility. Given our focus on those settings where greater operational autonomy can often be justified, we concentrate primarily on distributed applications and do not attempt a comprehensive review of the transmission system literature.

The most natural and integrated AI application comes in the form of \emph{forecasting} tools. In fact, one of the hardest challenges of modern power grids is anticipating uncertain future conditions\,---\,\eg residential loads, overall system imbalances, renewable generation, and energy prices. An extensive volume of research has thus tried to validate prediction models as support tools for more informed decisions, through, for instance, probabilistic forecasting~\citep{dumas2019probabilistic,toubeau2019multivariate,bottieau2020veryshortterm,vangompel2025imbalance} and fault detection and diagnosis~\citep{vangompel2022satellite,vangompel2023gnn,karabulut2025generalization}. 
Moreover, exploiting the known physics of specific systems, physics-based architectures (also referred to as gray-box) have been developed to grant more grounded system knowledge to data-driven tools~\citep{misyris2020pinn,drgovna2021physics,gokhale2022pinn,dinatale2022pcnn}.

Another substantial advance enabled by AI for power grids lies in the \emph{control} domain. 
In fact, as a reaction to the increasing responsibilities of end users in contributing to the balance of power grids and the liberalization of energy markets, a decentralized control paradigm has been adopted. This allows end users to actively exploit their flexibility to steer their assets and\,---\,through the incentive of financial remuneration\,---\,help balance the power grid. 
Techniques such as Model Predictive Control (MPC)~\citep{drgona2020mpc}\,---\,deeply rooted within mathematical optimization\,---\,have been broadly studied in the field~\citep{kouro2008model,venkat2008distributed,parisio2014model,smets2023strategic,karimimadahi2026icnn}, providing methods grounded on physical equations and constraints. 
Orthogonally, model-free techniques such as reinforcement learning\,---\,relatively new to the energy field\,---\, have been extensively studied and analyzed at varying application scales, ranging from residential and commercial control optimizations~\citep{nagy2023tenquestions,savino2025scalable,savino2025deploying,hou2024multi}, to grid-scale passive balancing~\citep{lago2020optimal,karimimadahi2024distributional,pavirani2025systemaware,rasic2025safe,jahromi2026adaptive}.
Aiming to combine the advantages of each family, hybrid methods have also been extensively researched~\citep{kiljander2021ema,arroyo2022reinforced,karimimadahi2025mpcrl,pavirani2024mcts,pavirani2025mcts,pavirani2026s3ts}.

Notably, a substantial volume of work has addressed the actual integration of AI in \emph{physical systems}. 
For instance, interpretability and trustworthiness of control policies have been partially addressed with human-interpretable rule distillation~\citep{gokhale2024distill2explain,gokhale2024xrl,karimimadahi2024correction,vanpuyvelde2025adt,razzano2025rule,piscitelli2026extracting}. Another line of work has been providing high-quality models or digital twins, to train and evaluate data-driven policies~\citep{vazquez2019citylearn,blum2021building,arroyo2022openai,nweye2025citylearn} and real-world integration APIs~\citep{vanpuyvelde2024homelabgym}.


Despite these advances, AI has not progressed to widespread deployment in power-system operations. 
We argue that deployment requires answering two related questions. 
First, where and with how much autonomy should AI be deployed? We contend that its authority should depend on the consequences of its possible failures (\cref{sec:failure_distribution}). 
Second, why does deployment remain limited even where substantial autonomy could already be justified? 
We identify three mutually reinforcing barriers concerning trust and operational evidence, interdisciplinary capabilities, and economic incentives, and argue that long-term field deployment should become a research priority in its own right (\cref{sec:deployment_barriers}).

\section{Premise: Where and How Should AI be Deployed} 
\label{sec:failure_distribution} 
The appropriate level of AI autonomy cannot be determined uniformly across the power system; it should depend on the consequences of possible failures.

Average performance alone provides an insufficient basis for this choice. 
For example, an AI controller with near-perfect average performance may be unsuitable for grid operation if a rare erroneous action can trigger a cascading outage.
Moreover, learned models may encounter operating conditions that are poorly represented in their training data, while still producing outputs with apparent confidence. 
We therefore argue that, in safety-critical large-scale applications, AI should support rather than replace human operators and established control mechanisms.
Its ability to process large volumes of heterogeneous data, anticipate uncertain conditions, detect emerging risks, and evaluate candidate actions at operational speed can substantially improve human decision-making.
Any AI-generated action should still satisfy explicit physical and operational constraints, pass through independent safety and fallback mechanisms, and remain subject to human approval before affecting the power system.

A different allocation of autonomy is justified at the distribution and end-user levels.
Applications such as residential energy management, demand response, flexibility provision, and energy trading generally involve failures whose consequences are predominantly financial and limited to a comparatively small number of participants. 
A poorly selected action may reduce comfort, miss a market opportunity, or produce a financial loss, but it will rarely threaten the operation of the entire power system. 
Failures are therefore more diffuse, bounded, and recoverable. 
For these applications, restricting AI to passive decision support may unnecessarily limit the potential benefits of such tools. 
AI systems can instead be granted direct control over flexible assets, provided that basic operational, contractual, and safety constraints remain enforced. 
This greater autonomy enables adaptation to changing user behavior and market conditions, as well as coordination at a scale that would be impractical under continuous human supervision.

Our central premise is thus that \emph{the more consequential the possible failures of an AI system, the more strictly its autonomy should be constrained}. 
AI deployment in power systems should not be governed by a universal threshold of model performance, but by a risk-sensitive allocation of control that reflects where, how, and at what scale failures propagate. 
This graded allocation is partly codified: the EU AI Act classifies AI acting as a safety component in electricity supply as high-risk~\citep[Annex III(2)]{aiact2024}, while draft Commission guidance indicates that systems which are merely informational or optimization-oriented fall outside that classification~\citep{eccommission2026guidelines}.
The relevant question is therefore not only \emph{what} it would take for AI to enter power-system operations, but also \emph{where}, \emph{when}, and with \emph{how much autonomy} it should be deployed.

\section{What Is Preventing AI Deployment in Power Systems?} 
\label{sec:deployment_barriers} 
The previous section established where and with how much autonomy AI should be deployed. 
Yet, even in applications where substantial autonomy could already be justified, deployment remains limited. 
Simple forecasting models already support many operational decision processes, but the transition from isolated predictions and experimental demonstrations to integrated operational systems has progressed slowly. 
We argue that this is no longer primarily an algorithmic problem. Rather, deployment is obstructed by three mutually reinforcing barriers: 
\begin{enumerate*}[(i)] 
\item an evidence and trust gap caused by limited interpretability and real-world validation; 
\item a capability gap between AI development and power-system operation; and 
\item an incentive gap between deployment costs and captured benefits. 
\end{enumerate*} 
We do not claim the algorithmic problems are solved\,---\,safety guarantees under distribution shift and generalization across grid topologies remain a largely open problem~\citep{marchesini2025rl2grid}\,---\,but that solving them would not, by itself, open up the path to more widespread deployment.

The first barrier is the limited basis on which users can reasonably \emph{trust} AI systems. 
Interpretability can partly address this barrier by allowing operators in safety-critical applications to understand and supervise AI recommendations, and by helping practitioners at the distribution and end-user levels assess the systems to which they delegate operational or financial decisions. 
Yet, trust cannot be established through interpretability or simulation alone. 
Simulators and benchmark environments are essential for reproducible experimentation, but inevitably abstract away imperfect measurements, communication failures, equipment degradation, human intervention, and changing operating conditions. Strong simulated performance therefore demonstrates technical potential, not operational readiness. 
Where both are available, simulation-based baselines and short test durations yield systematically higher reported savings than measured baselines over month-long tests~\citep{khabbazi2025lessons}.
Although some AI systems have been evaluated on physical assets (\eg in~\citep{gokhale2023real,karimi2024control,silvestri2024real,silvestri2025practical}), such studies remain exceptions. 
For instance, in building control — the sub-domain where field evidence has been catalogued most systematically — only 4\% of nearly 2,900 MPC and RL papers report field demonstrations, 71\% of those use experimental protocols that may overstate savings, and only 13 of 104 report deployment or maintenance costs~\citep{khabbazi2025lessons}. Long-term field tests are therefore essential to demonstrate that AI systems remain reliable, maintainable, and valuable after integration into real operational environments. 
Beyond validating performance, these pilots should expose failure modes, maintenance requirements, operator interactions, and the persistence of benefits over time. 
By producing credible evidence under actual operating conditions, long-term pilots can become a central lever for convincing practitioners that AI systems are not only promising in simulation, but dependable in practice.

The second barrier is the persistent \emph{separation between AI expertise and power-system practice}. 
Power-system operators have historically prioritized the safe and reliable operation of physical infrastructure, and energy firms lag other sectors in AI capability: concentrations of AI-skilled workers are around 40\% lower than in technology, finance, education, and media~\citep{iea2025employment}. 
Many organizations therefore lack the internal capabilities required to develop, integrate, and maintain AI systems~\citep{iea2026keyquestions}. 
Conversely, AI researchers often have limited access to operational environments and insufficient exposure to the workflows, constraints, and objectives that determine whether a model is useful in practice. 
This separation can produce technically promising prototypes that rely on unavailable data, address poorly aligned objectives, or prove difficult to integrate and monitor. 
Data infrastructure, software integration, monitoring, updates, and fallback procedures should therefore be treated as integral components of AI development rather than as downstream implementation tasks.
Closing the gap requires moving beyond pure academic prototypes and toward long-term collaborations in which researchers, technology providers, and operational users work together from problem formulation to field deployment.

The third barrier is the lack of sufficiently strong \emph{economic incentives} for AI deployment. 
Even when an AI system can improve flexibility, network use, or balancing performance, these improvements do not necessarily generate adequate returns for the organization implementing it. 
Deployment entails substantial costs and risks, while the resulting benefits may be distributed across system operators, market participants, and end users. 
More importantly, existing market rules, tariff structures, and regulatory frameworks do not always remunerate the services that AI-enabled systems can provide, even when they demonstrably support the grid. Over 70\% of EU households still lack a dynamic price contract~\citep{acer2025flexibility}, and household grid fees and taxes typically remain fixed regardless of whether a user actively provides flexibility, leaving little reward for behavior that eases system operation.
Closing this gap therefore requires market and regulatory arrangements that make flexibility and responsiveness viable to the actors providing them. 
Dedicated funding and regulatory support are also needed for early deployments, where individual organizations bear the cost and risk of producing operational evidence from which the wider sector can benefit. 
Without a credible opportunity to recover investments and generate value, technical progress alone will not make AI deployment economically viable.

The three barriers cannot be addressed independently. 
Long-term field projects should therefore become a central priority for AI research in power systems, bringing researchers, technology providers, operators, and end users together around deployments on real assets.
Beyond demonstrating performance, these projects should build operational expertise, reveal integration and maintenance requirements, and establish whether the benefits of AI persist under real conditions. 
Suitable investment, market, and regulatory arrangements must distribute their initial costs and risks while providing a credible route from experimental pilots to economically sustainable operation.

AI will not reach widespread deployment through better algorithms alone, but through sustained real-world experience that gives practitioners the evidence, capabilities, and incentives required to adopt it.

\section{Conclusions} 
\label{sec:conclusions} 
To conclude, our position is that the limited deployment of AI in power systems is no longer primarily an algorithmic problem. Even in applications where substantial autonomy could already be justified, progress is constrained by three mutually reinforcing barriers:
\begin{enumerate*}[(i)]
\item practitioners have little evidence on which to base trust, since most results are obtained in simulation and long-term evaluations on real assets remain rare; 
\item operators have limited internal capacity to develop, integrate, and maintain learning-based systems, while researchers have limited access to the operational environments in which those systems would run; and
\item even when an application is technically sound, current market rules, tariffs, and regulatory frameworks do not necessarily remunerate the services it provides, nor allow the organization bearing the deployment cost to recover it; 
\end{enumerate*}

These three barriers reinforce each other, and none of them is removed by an additional increment in simulated model performance. 
Field projects on real assets address all three at once: they produce evidence under actual operating conditions, build operational expertise on both academic and operational sides, and make the value of a given application measurable rather than assumed. 
Such projects are costly and slow, requiring suitable investment and regulatory support for early deployments that will result in evidence that benefits the sector well beyond the organization that produced it.

We therefore suggest that the field treats long-term deployment as a research contribution in its own right, rather than as an implementation step that follows the research. 
What is missing is not better algorithms, but the operational and interdisciplinary expertise that would allow practitioners to trust, with evidence, the value provided by AI.

\section*{Use of Generative AI} 
Generative AI tools were used during the preparation of this manuscript solely for language editing and grammatical correction. The authors reviewed and validated all generated suggestions and remain fully responsible for the manuscript's content, claims, interpretations, and conclusions.

\bibliographystyle{plainnat}
\bibliography{references}

\end{document}